\documentclass{iopjournal}

\usepackage{amsmath,amssymb}
\usepackage{graphicx}
\usepackage{booktabs,tabularx,array}
\usepackage[numbers]{natbib}

\renewcommand{\arraystretch}{1.12}
\newcolumntype{Y}{>{\raggedright\arraybackslash}X}
\newcommand{\kevnr}{\ensuremath{\mathrm{keV}_{\rm nr}}}
\newcommand{\kevee}{\ensuremath{\mathrm{keV}_{\rm ee}}}
\usepackage{lineno}
\hypersetup{hidelinks,pdftitle={From Detector Calibration to Discovery Calibration in Liquid-Xenon Astroparticle Experiments},pdfauthor={Shengchao Li and Juehang Qin}}
\renewcommand{\articletype}[1]{\noindent{\scriptsize\sffamily\bfseries\MakeUppercase{#1}}\par\vspace{2mm}}

\begin{document}

\articletype{Perspective}

\title{From Detector Calibration to Discovery Calibration in Liquid-Xenon Astroparticle Experiments}

\author{Shengchao Li$^{1,\dagger}$\orcid{0000-0003-0379-1111} and Juehang Qin$^{2,\dagger}$\orcid{0000-0001-8228-8949}}

\affil{$^1$Department of Physics, School of Science, Westlake University, Hangzhou 310030, China}

\affil{$^2$Natural Sciences and Science Education, National Institute of Education, Nanyang Technological University, Singapore 637616, Singapore}

\affil{$^\dagger$These authors contributed equally to this work.}

\email{lishengchao@westlake.edu.cn, juehang.qin@nie.edu.sg}


\begin{abstract}
Liquid-xenon time projection chambers now target light dark matter, solar $^8$B coherent neutrino scattering, and precision solar-neutrino measurements within the same detector. Their discovery reach increasingly depends on calibration that covers the signal region in the analysis observables and on propagating calibration uncertainties into the final inference. This Perspective examines three linked challenges: the sub-keV to few-keV nuclear-recoil response relevant to $^8$B neutrinos and light WIMPs; low-energy electronic-recoil response and radon-chain backgrounds relevant to pp neutrinos; and high-dimensional forward models connecting energy depositions to reconstructed observables. Recent neutron, internal-source, and radon-chain measurements illustrate how response, efficiency, and background constraints must be inferred jointly. We believe that with the increased number of science targets, it is crucial for calibration to target the science goals being pursued. We organize discovery calibration around three established tests: coverage of the signal region, propagation of calibration uncertainties to the physics parameter of interest, and validation beyond the fitted calibration sample.
\end{abstract}

\section{Discovery-oriented calibration in current-generation liquid-xenon experiments}

Dual-phase liquid-xenon time projection chambers (TPCs) now support a broad astroparticle program within a common target and readout. In these TPCs, interactions produce prompt scintillation (S1) and delayed electroluminescence signals (S2) from drifted ionization electrons. Alongside standard weakly interacting massive particle (WIMP) searches approaching the neutrino fog, the same instruments probe light dark matter, solar $^8$B coherent elastic neutrino--nucleus scattering (CE$\nu$NS), pp solar neutrinos, and low-energy electronic-recoil (ER) new physics \cite{aprile_doke_2010,xenonnt_detector_2024,lz_detector_2020,xlzd_2025,pandaxxt_2025}. This expanding set of science channels calls for a discovery-oriented approach to calibration, in which the calibration data are chosen to cover the signal region and relevant backgrounds of each target.

Calibration programs in liquid xenon were largely developed for the standard WIMP search, and we can still see this historical influence from the focus on band-fitting. Discovery-oriented calibration starts instead from the intended inference. Which calibration data are needed is set by the target signal's distribution in the observables used for inference, the backgrounds with which it is degenerate, and the required model validation. We use three established operational tests throughout this article: the calibration must cover the signal region across energy, position, and the analysis observables, or establish a validated mapping to it; its uncertainties must be fully propagated to the physics parameter of interest without losing correlations; and the resulting forward model must be validated on data excluded from parameter estimation. The most direct examples arise where the signal lies at threshold or overlaps an intrinsic background.

The low-threshold nuclear-recoil (NR) program has enabled both light-WIMP searches and solar $^8$B CE$\nu$NS. XENONnT and PandaX-4T first reported indications near $2.7\sigma$, LZ subsequently measured the signal with a significance of $4.5\sigma$, and the latest XENONnT analysis confirms the LZ measurement at $3.3\sigma$ significance~\cite{xenonnt_cevns_2024,pandax4t_cevns_2024,lz_lightdm_cevns_2025,xenonnt_cevns_latest_2026}. Establishing this channel characterizes the knee of the neutrino fog and opens a neutral-current solar-flux measurement with sensitivity to non-standard interactions~\cite{amaral_nsi_2023,amaral_nsi_inference_2025}. Its recoil spectrum resembles that of a spin-independent WIMP near 5.5--6 GeV/$c^2$, with both signals concentrated below approximately 5 \kevnr\ \cite{xenonnt_lightdm_2024,lz_lightdm_cevns_2025}. Calibration must constrain light and charge yields, their fluctuations, and event acceptance, across the approximately 0.3--5 \kevnr\ signal region.

The pp-neutrino program presents a different calibration problem. The signal appears as a smooth ER spectrum among radon daughters, noble-gas contaminants, activated isotopes, and detector backgrounds. Current experiments have entered the measurement regime: XENONnT reports a $5.0\sigma$ solar-neutrino signal in 2.46 tonne-years and derives a pp flux of $(10.2\pm2.0)\times10^{10}\,{\rm cm^{-2}\,s^{-1}}$, while PandaX-4T obtains a $2.2\sigma$ indication and a flux of $(8.5\pm3.5)\times10^{10}\,{\rm cm^{-2}\,s^{-1}}$ \cite{xenonnt_solar_pp_2026,pandax4t_pp_2026}. A precision measurement would constrain the low-energy electron-neutrino survival probability and neutrino non-standard interactions. At 300 tonne-years, a DARWIN study projects relative precisions of 5\% on $\sin^2\theta_{\rm W}$ and 4\% on the electron-neutrino survival probability under its specified low-background scenario \cite{darwin_solar_2020}.
As the pp-neutrino signal is indistinguishable from a flat $^{214}$Pb background at low energies, any measurement with high significance, such as the aforementioned XENONnT result, must have an approach to constrain this $^{214}$Pb background and other flat ER backgrounds without relying on a low-energy fit. This can be enabled by measuring the ratio between $^{214}$Pb beta decays and alpha decays in the same decay chain under calibration conditions~\cite{xenonnt_pbbr_2026,xenon1t_radon_tagging_2024}, or by ensuring that the detector response is well-understood and linear up to $\sim 300\,\mathrm{keV}$ where additional features in the $^{214}$Pb spectrum can be observed~\cite{xenonnt_pbbr_2026}. The precision of this high-energy-fit approach is ultimately limited by the systematic uncertainty on the ground-state branching ratio, discussed in section~\ref{sec:radon}. In addition, such a measurement would require a calibrated ER response and efficiency, and the spectral shapes, spatial distributions, and time dependence for the dominant backgrounds.

The third problem is high dimensionality. Corrected $S1$ and $S2$, position, time, veto and waveform information, and detector-state variables can enter the inference. Differentiable likelihoods, simulator-driven response models, and emerging likelihood-free methods can speed up inference, retain information lost in reduced observables, or both, but they require calibration data that constrain and validate the underlying forward model~\cite{flamedisx_2020,xenonnt_wimp_model_2025,pandax4t_srm_2024}.

The following sections trace these three tests (signal-region coverage, uncertainty propagation, and held-out validation) through low-energy NR calibration, low-energy ER and radon-chain measurements, and the forward models that connect both to a discovery likelihood. Table~\ref{tab:three_tests} summarizes the three tests and examples of how current experiments meet them.

\begin{table}[t]
\caption{The three operational tests for discovery-oriented calibration, the requirement each imposes, and examples from current experiments.}
\centering
\begin{tabularx}{\linewidth}{@{}p{0.22\linewidth}YY@{}}
\toprule
Operational test & What it requires & Examples in current experiments \\
\midrule
Signal-region coverage & Calibration data span the signal region in energy, position, and the analysis observables, or a validated mapping to it is established & $^{88}$YBe recoils covering the $^8$B and light-WIMP region (section~\ref{sec:nr}); internal ER sources covering the pp region (section~\ref{sec:er}) \\
Uncertainty propagation & Calibration uncertainties reach the physics parameter of interest with correlations intact & LZ $^8$B rate nuisance from yield posteriors (section~\ref{sec:nr}); XENONnT $^{214}$Pb rate transfer and PandaX nuisance-impact study (section~\ref{sec:er}) \\
Held-out validation & The forward model is tested on data excluded from parameter estimation & Closest current practice: LZ's accidental-coincidence model tests on sidebands and control samples (section~\ref{sec:modeling}); fully held-out validation remains atypical \\
\bottomrule
\end{tabularx}
\label{tab:three_tests}
\end{table}

\section{Low-energy nuclear-recoil calibration near threshold}
\label{sec:nr}

\subsection{From standard NR calibration to threshold calibration}

Broad-spectrum neutron sources such as AmBe and $^{252}$Cf, D--D neutron generators, and small-detector scattering measurements have been used to measure the light and charge yields of liquid xenon for nuclear recoils, and to fit the NR band and the approximate mapping between recoil energy and $S1$ and $S2$ \cite{sorensen_2009,manzur_2010,lux_dd_2016,verbus_2017,xenonnt_reco_2025,pandaxi_first_2014}. AmBe and AmLi also calibrate neutron-veto tagging efficiencies~\cite{xenonnt_reco_2025,lz_calibration_2024}. Near threshold, the yields alone do not define the usable recoil-energy range. The intrinsic production and fluctuation of scintillation and ionization quanta, the probability to reconstruct and select the event, and accidental coincidence backgrounds all contribute to the effective threshold. A discovery-oriented calibration must constrain these components. The two- or three-PMT $S1$ coincidence requirement affects near-threshold acceptance and accidental-coincidence rates~\cite{lz_lightdm_cevns_2025,xenonnt_cevns_latest_2026}.

D--D data are especially valuable because resolved double scatters allow the recoil energy to be reconstructed kinematically, as the incident neutron energy and the two reconstructed vertices determine the scattering angle and recoil energy \cite{lux_dd_2016,verbus_2017}. LUX used this approach to measure xenon light and charge yields at sub-keV energies, reaching approximately 0.45 \kevnr\ in scintillation and 0.27 \kevnr\ in ionization \cite{lux_subkev_2025}. A recent PandaX-4T conference study instead used the smaller second $S2$ signal in double-scatter neutron events as a softer calibration sample, which lowers the energy down to which the neutron data constrain the fitted charge yield from 1.25 to 0.61 \kevnr, defined as the energy below which the yield can be removed from the model without worsening the fit by one standard deviation \cite{pandax_low_nr_2026}. At these energies, small scattering angles, vertex resolution, merged $S2$ signals, and threshold selection affect the recoil energy inferred from the scattering kinematics, motivating us not to over-rely on this single calibration.

\subsection{Photoneutron calibration}
\label{sec:photoneutron}

\begin{figure}[t]
\centering
\begin{minipage}{0.48\linewidth}
\centering
\includegraphics[width=\linewidth]{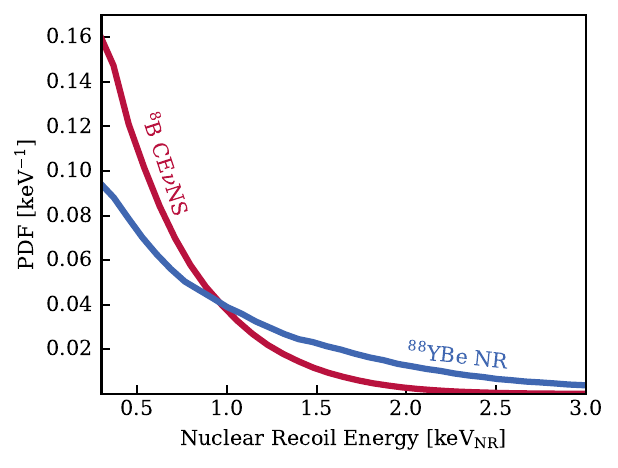}
\end{minipage}\hfill
\begin{minipage}{0.48\linewidth}
\centering
\includegraphics[width=\linewidth]{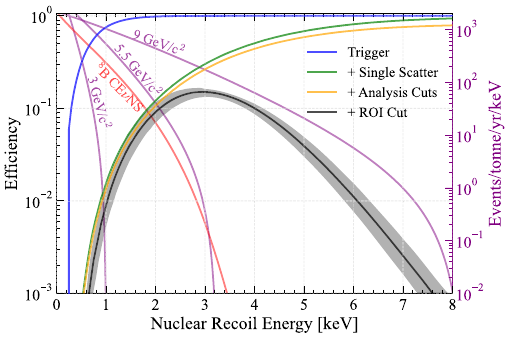}
\end{minipage}
\caption{Low-threshold NR calibration is valuable when the calibration recoil spectrum overlaps the expected signal spectrum. Left: XENONnT's $^{88}$YBe recoil spectrum compared with the solar $^8$B CE$\nu$NS recoil spectrum. Right: LZ's NR detection efficiency, with $^8$B CE$\nu$NS and light-WIMP recoil spectra overlaid. Figures reproduced from Refs.~\cite{xenonnt_ybe_2024,lz_lightdm_cevns_2025} under CC BY 4.0.}
\label{fig:nr_threshold}
\end{figure}

The next step is to bring the calibration recoil spectrum closer to that of the expected signal. MeV D--D neutrons reach the 0.3--5 \kevnr\ region only through restricted kinematics, whereas photoneutron sources populate it directly: the 152 keV neutrons of an $^{88}$YBe source produce a maximum xenon recoil energy of about 4.6 \kevnr, close to the roughly 4 \kevnr\ endpoint of the solar $^8$B recoil spectrum \cite{strigari_2009} and within the recoil range expected from few-GeV dark matter. Figure~\ref{fig:nr_threshold} shows this overlap together with the steeply varying detection efficiency. A calibration that populates the signal region reduces the required extrapolation. In addition, the similarity between the spectra of the calibration source and the signal reduces the sensitivity of the inferred signal rate to uncertainties in the shape of the yield curves and in energy-dependent corrections, because those nuisances shift the calibration and signal predictions together and largely cancel in the transfer between them. The cancellation is partial, since the two spectra are not exactly the same and have different data-taking conditions and spatial distributions. The benefit of this is maximized if the correlation between parameters, such as the posterior shape on the NEST parameters, survives into the science likelihood, for example through a joint fit, a correlated nuisance term, or an approximate posterior; a yield band published with its correlations discarded loses information and overestimates the uncertainty on the integrated rate as the poor energy resolution results in a high shape uncertainty in the yield curves relative to the statistical uncertainty on the total count~\cite{xenonnt_ybe_2024}. Retaining these correlations has costs that depend on the method. A joint fit, for example, requires the calibration likelihood and its background model to be maintained within the science analysis, whereas a correlated Gaussian nuisance term is simpler to use but describes a non-Gaussian posterior poorly. With low calibration statistics, the posterior is more likely to be non-Gaussian or shaped by the prior and by parameter bounds, so posterior samples or an approximate posterior retain more of its structure than a covariance matrix does. When the science data instead contain few signal events, their statistical uncertainty dominates and the gain from retaining the correlations is smaller.
In addition, where the signal and calibration spectra are approximately matched as with the $^{88}$YBe calibration for the $^8$B channel, one approach to estimate the required calibration exposure is to require that the statistical uncertainty of the calibration, propagated as a systematic uncertainty on the final result, remain subdominant to the statistical uncertainty of the science data.

\begin{figure}[t]
\centering
\includegraphics[width=\linewidth]{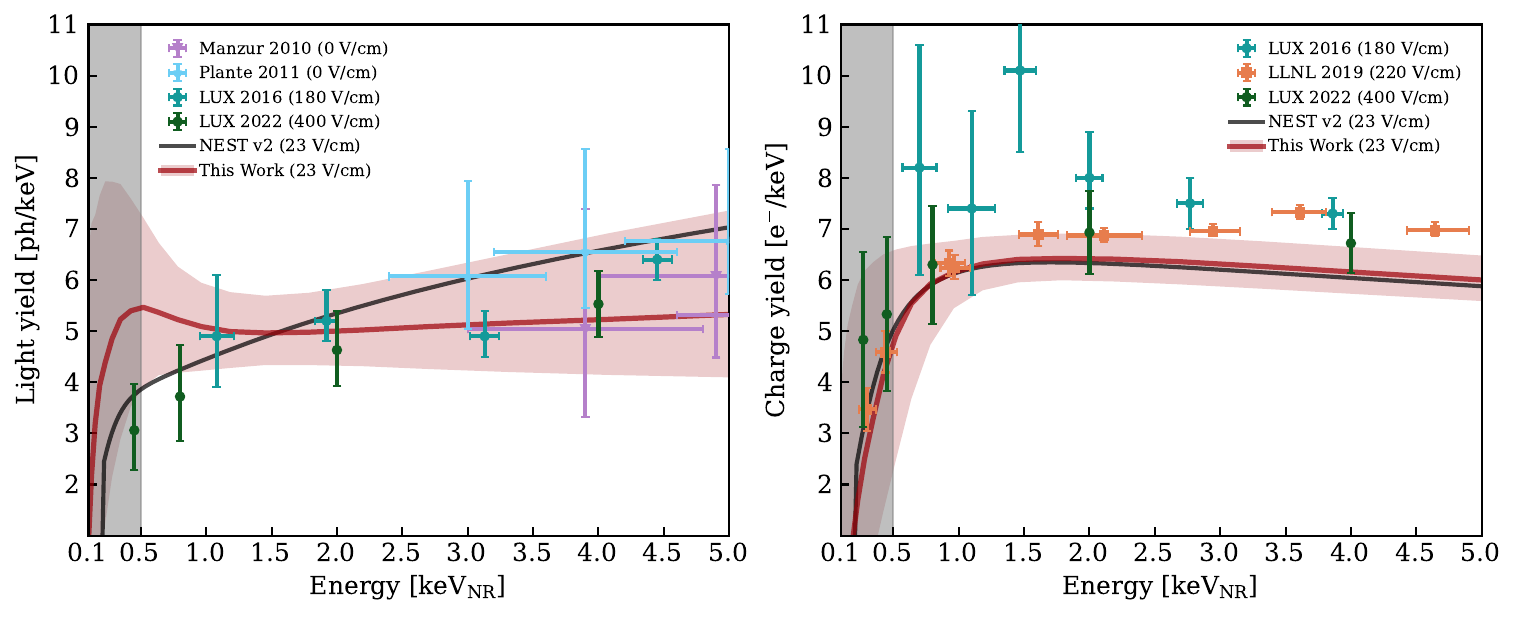}
\caption{Light and charge yields extracted from the XENONnT $^{88}$YBe calibration. The uncertainty bands are propagated together with the efficiency and accidental-background model. Figure reproduced from Ref.~\cite{xenonnt_ybe_2024} under CC BY 4.0.}
\label{fig:ybe_yields}
\end{figure}

XENONnT's $^{88}$YBe calibration had to contend with the source's intense gamma field and with accidental pairing of small $S1$ and $S2$ signals. A Y-PVC configuration provided a gamma-only control sample to inform the background models, and to build confidence in the detection of neutrons near the detector threshold. The neutron events and a background model validated with Y-PVC data were then used to constrain the signal model via the NEST parameterization~\cite{nest_review_2025}. The result, shown in figure~\ref{fig:ybe_yields}, constrained the light yield from $0.30\pm0.02$ to 5.0 \kevnr\ and the charge yield from $0.66\pm0.04$ to 5.0 \kevnr\ \cite{xenonnt_ybe_2024}. The event building efficiency for the $^8$B CE$\nu$NS measurement was also validated using this and other calibration datasets~\cite{xenonnt_cevns_latest_2026}.

LZ has independently applied a photoneutron calibration, supported by two control datasets: a YMg configuration, in which the beryllium is replaced with magnesium so that the $^{88}$Y gamma field is retained without neutron production, and 35 days of background data taken without any calibration source present, which together constrain the gamma-ray and detector backgrounds in the YBe sample. Its reported sensitivity ranges are 1.8--4.6 \kevnr\ for charge yield and 2.6--4.6 \kevnr\ for light yield, reflecting the specific accepted spectrum and detector response \cite{lz_ybe_2025}. In the LZ $^8$B and light-dark-matter analysis, posterior light- and charge-yield curves from a dedicated D--D calibration are propagated into a combined NR-rate nuisance; this calibration reduces the response uncertainty on the predicted $^8$B event count by approximately 30\% relative to the default NEST model \cite{lz_lightdm_cevns_2025}. D--D and photoneutron data provide complementary constraints: spectral similarity, response precision, accepted statistics, and backgrounds all enter the choice of calibration source.

The same reasoning applies to the ER program, where dispersed internal sources populate the pp-neutrino signal region directly. The cancellation, however, is limited to nuisances that shift the calibration and signal predictions together, such as yields and energy-dependent corrections; source transport, detector efficiency, and accidental-coincidence and few-electron backgrounds affect the calibration and science samples differently, so they remain part of the inference and grow in importance as the calibration is pushed towards threshold.

Scaling to the multi-ten-tonne designs of XLZD and PandaX-xT adds a spatial-extrapolation problem. Both concepts pair injected radioisotopes for bulk ER mapping with neutron-source measurements of the NR response \cite{xlzd_2025,pandaxxt_2025}. The XLZD design study further notes that liquid-xenon self-shielding and the short neutron interaction length restrict external-source calibrations largely to the TPC periphery \cite{xlzd_2025}. Predictions for central-volume NR events must consequently combine peripheral NR constraints, bulk detector maps derived from dispersed ER sources, and a response model whose spatial validity and extrapolation uncertainty are tested explicitly. This makes signal-like calibration even more important, because it reduces the extrapolation distance and the associated systematics.

\section{Low-energy ER calibration and radon-chain backgrounds}
\label{sec:er}

\subsection{Internal calibration sources for ER response}

Low-energy ER calibration has two layers: calibrating the detector response, efficiencies, and thresholds, and constraining the rate of a dominant background that is indistinguishable from the signal. No single calibration source spans the required energy, position, time, and topology space, so complementary sources must constrain a common detector-response model. The 2.82 and 0.27 \kevee\ electron-capture lines of $^{37}$Ar calibrate the threshold energy scale, reconstruction bias, and selection efficiency, as demonstrated in XENON1T \cite{xenon1t_ar37_2022}. Tritium provides a distributed beta continuum with an 18.6 keV endpoint for the ER band and recombination response \cite{lux_tritium_2016}. LUX extended the beta-response measurements to 145 keV with $^{14}$C-labeled methane~\cite{lux_beta_2019}. The 32.1 and 9.4 keV transitions of $^{83m}$Kr supply high-statistics spatial and temporal maps of light collection, charge response, and electric-field evolution \cite{lux_kr83m_2017,xenonnt_reco_2025}. These sources establish how an ER deposition is detected; however, the dominant backgrounds still need to be constrained. Higher-energy lines from $^{129m}$Xe and $^{131m}$Xe constrain the ER energy scale and detector gains~\cite{xenonnt_reco_2025,lz_wimp_2025,pandax4t_pp_2026}.

\subsection{Calibration to constrain background rates}

\begin{figure}[t]
\centering
\includegraphics[width=0.86\linewidth]{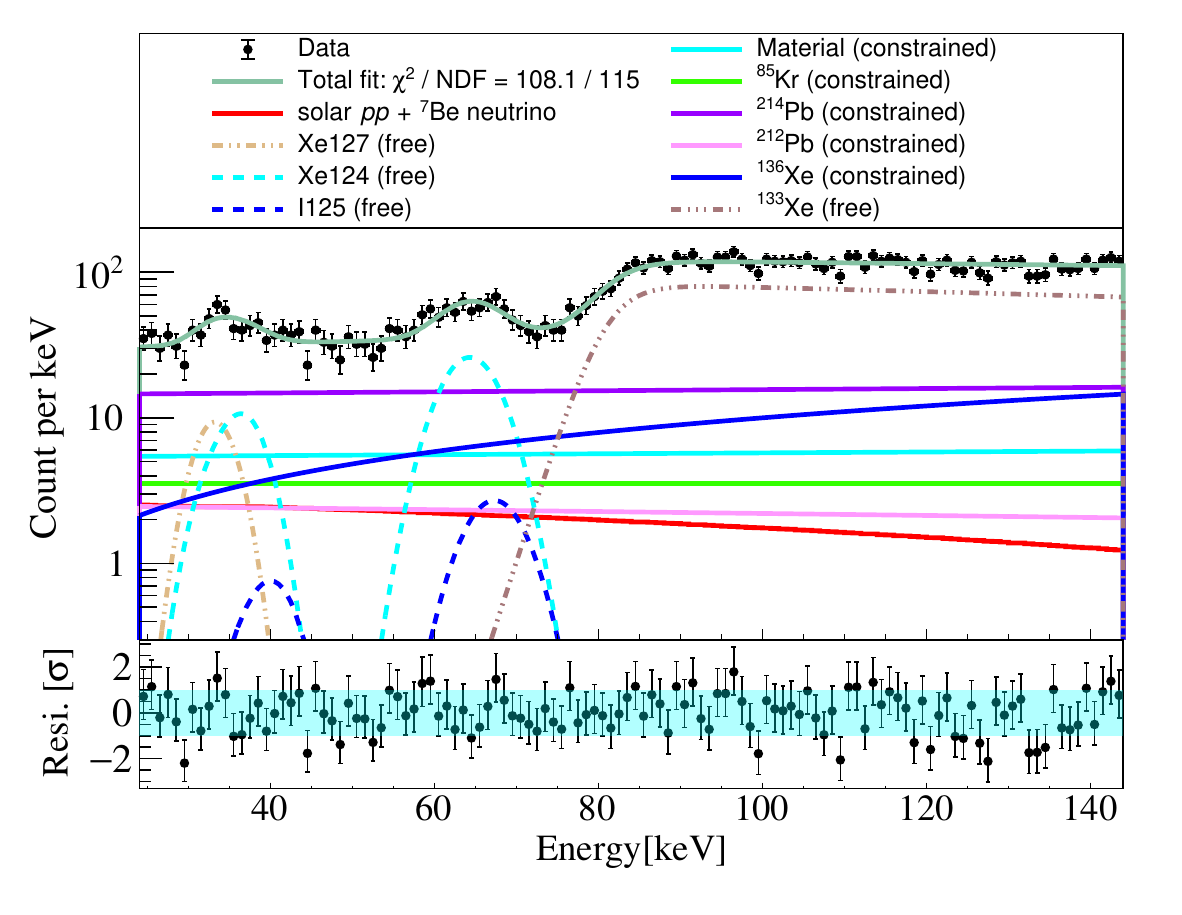}
\caption{The 2024 PandaX-4T commissioning-run pp-neutrino fit, retained as a historical illustration of the low-energy ER inference problem because it displays the overlapping components directly. The later PandaX-4T analysis jointly fits high- and low-$^{39}$Ar periods and quantifies each constrained nuisance's impact on the solar-neutrino normalization. Figure reproduced from Ref.~\cite{pandax4t_pp_2024} under CC BY 3.0.}
\label{fig:pandax_pp_fit}
\end{figure}

The pp-neutrino signal is nearly flat at low energies, so its inference depends on constraining all beta-decay backgrounds that are flat in the same energy range without relying on a fit to the low-energy ER region. PandaX-4T reports a combined Run~0+2 pp flux of $(8.5\pm3.5)\times10^{10}\,{\rm cm^{-2}\,s^{-1}}$, corresponding to a relative uncertainty of about 41\%. Its Run~2 analysis uses a simultaneous spectral fit to high- and low-$^{39}$Ar periods, informed by spatial, multiple-scatter, and time-evolution studies \cite{pandax4t_pp_2026}. Its nuisance-impact study measures each contribution as the change in the uncertainty of the fitted Run~2 pp+$^{7}$Be normalization, $\mu = 1.42\pm0.63$ relative to the standard solar model (about 44\% relative uncertainty), when the corresponding constraint term is removed from the likelihood. It identifies $^{39}$Ar and $^{85}$Kr as the largest systematic contributions, 0.39 and 0.38 respectively, compared with 0.13 from the detector energy-response model; these correlated contributions are not quadrature-additive. These nuisance impacts connect background calibration directly to the parameter of interest. Figure~\ref{fig:pandax_pp_fit} retains the earlier commissioning-run fit because it displays the overlapping components directly.

Design studies for XLZD and PandaX-xT make the required noble-gas control quantitative. XLZD targets a $^{222}$Rn activity of $0.1\,\mu{\rm Bq\,kg^{-1}}$ and a natural-krypton concentration below 0.03 ppt, while PandaX-xT specifies design levels below $0.5\,\mu{\rm Bq\,kg^{-1}}$ for $^{222}$Rn and $2\,{\rm nBq\,kg^{-1}}$ for $^{85}$Kr \cite{xlzd_2025,pandaxxt_2025}. The krypton requirements use different observables---natural-krypton concentration and $^{85}$Kr activity---and their numerical values are therefore not directly comparable. In both concepts, leaks or outgassing can change krypton after purification and radon is continually supplied by material emanation, so assay history and purification state must enter the time-dependent background model. Even at these design activities, constraining the residual populations would still help conserve the systematic budget.

\subsection{Constraining the radon-chain backgrounds via calibration}
\label{sec:radon}

One key irreducible background that can be constrained via calibration is $^{214}$Pb, produced in the intrinsic $^{222}$Rn decay chain and a leading background in pp-neutrino and other low-energy ER analyses \cite{xenonnt_er_2022,xenonnt_radonremoval_2025}. The $^{220}$Rn chain instead enters the analysis as an injected calibration source: dedicated $^{220}$Rn sources, developed from component studies through XENON100 and XENONnT, introduce a distributed $^{212}$Pb ER population in the real electric field, xenon flow, optical response, reconstruction, and selection environment \cite{rn220_source_lang_2016,rn220_kobayashi_2016,xenon100_rn220_2017,xenonnt_rn220_2023}. These data constrain ER response and efficiency and probe daughter transport, plate-out, and topology.

For $^{222}$Rn, the measured activity does not directly specify the fiducial low-energy $^{214}$Pb rate, and instead only serves as an upper bound. This is because the overall $^{214}$Pb rate is influenced by various effects including convection, charged-daughter transport, and plate-out~\cite{xenonnt_solar_pp_2026}, whereas how many events enter the analysis region is further influenced by shape uncertainties in the beta spectrum. XENONnT's online radon-removal program reached a detector-averaged concentration of $(0.90\pm0.02{\rm(stat)}\pm0.07{\rm(syst)})\,\mu{\rm Bq\,kg^{-1}}$, at which the residual radon background is comparable to the solar-neutrino ER contribution \cite{xenonnt_radonremoval_2025}; in this regime, constraining the $^{214}$Pb rate at low energies is crucial to observing the pp-neutrino signal.

XENONnT performed a dedicated calibration with a $^{222}$Rn source, which allowed a study of the relation between the rate of $^{222}$Rn alphas and the $^{214}$Pb-dominated ER rate between 10 and 70 keV, yielding $A(^{214}{\rm Pb})/A(^{222}{\rm Rn})=0.66\pm0.03$ after detector-response and ground-state branching-ratio corrections; $^{214}$Po alpha ratios were then used to test the transfer between calibration and science periods. The resulting $^{214}$Pb activities were $(1.39\pm0.07)\,\mu{\rm Bq\,kg^{-1}}$ in SR0 and $(0.76\pm0.03)\,\mu{\rm Bq\,kg^{-1}}$ in SR1b~\cite{xenonnt_solar_pp_2026}.

$^{212}$Pb, on the other hand, requires a different transfer model. Short $^{220}$Rn source injections do not establish equilibrium among the daughter activities, so coupled Bateman equations including decay, removal or plate-out, and an empirical recovery term were fitted simultaneously to the $^{212}$Po alpha and $^{212}$Pb ER rates. The inferred $^{212}$Pb activities in science data were $(0.038\pm0.007)\,\mu{\rm Bq\,kg^{-1}}$ for SR0 and $(0.034\pm0.004)\,\mu{\rm Bq\,kg^{-1}}$ for SR1b \cite{xenonnt_solar_pp_2026}. Source dynamics and daughter transport must therefore enter the calibration-to-background transfer directly; a simple alpha-to-beta scaling is insufficient.

These calibration campaigns have also enabled direct XENONnT measurement of the $^{212}$Pb and $^{214}$Pb beta-decay branching ratios~\cite{xenonnt_pbbr_2026}. The reported ground-state branching ratios are $(14.75\pm0.20{\rm(stat)}^{+0.14}_{-0.40}{\rm(syst)})\%$ and $(9.8\pm0.3{\rm(stat)}^{+0.8}_{-0.2}{\rm(syst)})\%$, respectively. PandaX independently obtained $(11.3\pm0.5)\%$ for the $^{214}$Pb ground-state branch using tomographic beta--gamma spectroscopy, consistent with the XENONnT measurement~\cite{pandax_pbbr_2025,xenonnt_pbbr_2026}. Ground-state beta decays predominantly form single-site events, while excited-state branches add de-excitation gamma rays and alter the single-site/multiple-site mixture. The ground-state branching ratio therefore directly scales the flat low-energy $^{214}$Pb rate expected for a given radon activity; this is also why the $A(^{214}{\rm Pb})/A(^{222}{\rm Rn})$ measurement above required a ground-state branching-ratio correction. The $^{214}$Pb ground-state branching-ratio measurements have relative uncertainties of approximately 4--9\%. This uncertainty enters the background budget of precision pp-neutrino measurements~\cite{darwin_solar_2020}.

In addition, radon-chain calibrations are one of the primary ways to fit the ER band, and can help measure the spectral shapes of the $^{212}$Pb and $^{214}$Pb beta decays, whose theoretical predictions still carry significant uncertainties: for $g_{\rm A}=0.7$--1.0, full calculations predict 15.0--23.2\% fewer $^{214}$Pb events and 12.1--19.0\% fewer $^{212}$Pb events in the 1--15 keV region than an allowed-shape treatment \cite{haselschwardt_2020,ramalho_2024}. A challenge is to construct an ER model that correctly propagates all of these related, and hence possibly correlated, uncertainties into inference without losing information.

Table~\ref{tab:source_science} summarizes published calibration measurements and their connections to science analyses.

\begin{table}[!htbp]
\caption{Published calibration measurements in liquid xenon and their science applications. Experiments are representative examples; years refer to the cited publications. Energy entries distinguish source lines or endpoints from measured response ranges. The D--T measurement was performed in a small TPC; deployment in XLZD is a future design option~\cite{xlzd_2025}.}
\label{tab:source_science}
\centering
\footnotesize
\setlength{\tabcolsep}{3pt}
\renewcommand{\arraystretch}{1.12}
\begin{tabularx}{\linewidth}{@{}>{\raggedright\arraybackslash}p{0.085\linewidth}>{\raggedright\arraybackslash}p{0.18\linewidth}>{\raggedright\arraybackslash}p{0.23\linewidth}YY@{}}
\toprule
Source & Experiment (year) & Energy feature or response reach & Constrained quantities & Science use \\
\midrule
$^{37}$Ar & XENON1T (2023)~\cite{xenon1t_ar37_2022} & 0.27 and 2.82 keV lines & Low-energy light/charge response and reconstruction efficiency & Low-energy ER response \\
CH$_3$T & LUX (2016)~\cite{lux_tritium_2016} & Beta endpoint: 18.6 keV & ER band, light/charge yields and recombination & ER response and ER/NR discrimination \\
$^{14}$CH$_4$ & LUX (2019)~\cite{lux_beta_2019} & Beta endpoint: 156 keV; measured beta response to 145 keV & ER light/charge yields and field-dependent recombination & ER response over an extended energy range \\
$^{83m}$Kr & LUX (2017); XENONnT (2025)~\cite{lux_kr83m_2017,xenonnt_reco_2025} & 32.1 and 9.4 keV transitions & Spatial and temporal $S1$/$S2$ response maps & Corrections shared by NR and ER analyses \\
$^{220}$Rn & XENONnT (2023, 2026)~\cite{xenonnt_rn220_2023,xenonnt_solar_pp_2026} & Low-energy ER calibration below 30 keV & ER response and selection efficiency & pp-neutrino and low-energy ER analyses \\
$^{222}$Rn & XENONnT (2026)~\cite{xenonnt_solar_pp_2026} & ER-rate window: 10--70 keV & Transfer between $^{214}$Pb beta rate and $^{222}$Rn alpha activity & Radon-background normalization for pp neutrinos \\
$^{129m}$Xe & XENONnT (2025)~\cite{xenonnt_reco_2025} & 236 keV line & Light/charge gains and combined energy scale & ER energy response \\
$^{131m}$Xe & LUX (2019); XENONnT and LZ (2025); PandaX-4T (2026)~\cite{lux_beta_2019,xenonnt_reco_2025,lz_wimp_2025,pandax4t_pp_2026} & 164 keV line & Energy scale, light/charge gains, and spatial/temporal response & ER energy response and detector stability \\
$^{88}$YBe & XENONnT (2026); LZ (2025)~\cite{xenonnt_ybe_2024,lz_ybe_2025} & Yield reach in \kevnr: XENONnT, $L_y$: 0.30, $Q_y$: 0.66; LZ, $L_y$: 2.6, $Q_y$: 1.8 & Low-energy NR light and charge yields & $^8$B CE$\nu$NS and light-WIMP response \\
D--D & LUX (2025); LZ (2026)~\cite{lux_subkev_2025,lz_lightdm_cevns_2025} & LUX yield reach in \kevnr: $L_y$: 0.45, $Q_y$: 0.27 & Kinematic NR yield measurements; LZ response posteriors propagated to NR rate & $^8$B CE$\nu$NS and light-WIMP response \\
AmBe & XENONnT (2025)~\cite{xenonnt_reco_2025} & Broad neutron spectrum; accompanying 4.4 MeV gamma & NR response and neutron-veto tagging efficiency & WIMP response and neutron-background rejection \\
AmLi & LZ (2024, 2026)~\cite{lz_calibration_2024,lz_lightdm_cevns_2025} & Neutrons up to 1.5 MeV; NR endpoint about 45 \kevnr & NR response, selection and veto efficiencies; accidental-coincidence checks & WIMP response and background constraints \\
$^{252}$Cf & PandaX-I (2014)~\cite{pandaxi_first_2014} & Broad fission-neutron spectrum & NR band, ER/NR discrimination and event-selection response & WIMP-search calibration \\
D--T & LLNL small TPC (2022)~\cite{pershing_dt_2022} & 14.1 MeV neutrons; measured NR range: 39--426 \kevnr & NR light/charge yields; field dependence up to 306 \kevnr & High-energy NR searches \\
\bottomrule
\end{tabularx}
\end{table}

\section{From calibration data to discovery likelihoods}
\label{sec:modeling}

\subsection{Calibration constraints on the forward model}

A discovery likelihood begins with a forward model. Recoil energy and particle type determine the production and recombination of scintillation photons and ionization electrons; detector fields, optical collection, electron transport, and extraction convert those quanta into signals; reconstruction and event selection then map the signals into the observables used for inference. Calibration can be used to constrain both the parameters of this complete chain and the models within,
\begin{equation}
\{\mathrm{energy,\ recoil\ type}\}
\longrightarrow
\{\mathrm{quanta}\}
\longrightarrow
\{\mathrm{detector\ signals}\}
\longrightarrow
\{\mathrm{reconstructed\ observables}\}.
\end{equation}
NR, ER, internal-source, and sideband data constrain different parts of the chain and often share parameters or detector-state dependencies.

Calibration uncertainties should enter this forward model as constrained parameters with their correlations. Fixing a best-fit yield curve or efficiency before the science fit can hide degeneracies between response, acceptance, and background morphology. A joint calibration-and-science likelihood, or an equivalent likelihood that, for example, is marginalized over or constrained by a calibration posterior, preserves those constraints when predicting the signal and background distributions. This is particularly important where the energy resolution is poor, and shape uncertainties are poorly constrained even if the absolute integrated yield over an energy window is measured with low uncertainty.

Only part of a calibration result transfers between experiments, and which part is determined by where in the forward model the constraint attaches. NEST models quanta production, NR quenching, and recombination, with light and charge yields and their fluctuations constrained by calibration measurements~\cite{nest_review_2025}. Microphysical constraints at this level, such as light and charge yields at specified recoil type, energy, and electric field, can inform several experiments. Experiment-specific forward models, such as the PandaX-4T signal-response model, extend the chain through detector conditions, reconstruction, corrections, and selections \cite{pandax4t_srm_2024}; light collection, charge extraction, reconstruction efficiency, event building, and selections are predominantly detector-specific, so constraints at this level are not portable. Separating these levels is essential when comparing constraints across experiments or reusing them in a new detector model.

LZ uses NEST priors informed by earlier LUX yield measurements where its own D--D data have limited low-energy sensitivity~\cite{lz_lightdm_cevns_2025}. Such reuse remains limited across experiments, which may partly reflect differences in drift-field conditions. Transferring yield constraints across electric-field conditions merits further work between the collaborations. An upgraded XENON detector and closer integration of the XENON and LZ communities could facilitate such studies.

The cases above instantiate the first two operational tests: coverage of the signal region and uncertainty propagation. XENONnT's $^{88}$YBe data directly cover the $^8$B recoil region; LZ propagates calibrated NR-response uncertainty into a rate nuisance; and PandaX quantifies how individual background constraints change the uncertainty of the fitted solar-neutrino normalization. The third test, held-out validation, concerns predictions beyond the fitted calibration sample.

\subsection{Validation and likelihood-ready calibration products}
\label{sec:validation}

Here we use \emph{likelihood-ready calibration} as an operational term for a result packaged so that an analysis can evaluate or deform its signal and background models as functions of the relevant nuisance parameters. Depending on the analysis, the joint constraints may be represented by likelihood terms, posterior samples, or covariance matrices where a Gaussian approximation is adequate, together with response surfaces, efficiency maps, and deformable templates \cite{direct_dm_reporting_2021}. Each product also needs metadata describing the energy, field, position, time, and topology range over which it was constrained. These domains determine where interpolation is supported and where the physics analysis relies on extrapolation. It should also be noted that a likelihood-ready calibration is not sufficient in isolation; the inference pipeline needs to be able to accommodate such a calibration product, such as by allowing more complex constraints than independent quadratic constraints in a profile likelihood, or by providing sufficiently high computational performance for marginalization over a sampled posterior.

Validation should be separated from parameter estimation wherever the available data allow.
Agreement with the data used in the fit is the weakest check: it says nothing about whether the model predicts data it has not seen.
A stronger held-out test uses data excluded from parameter fitting and model selection, split along a variable that could plausibly drive model failure, such as source, run, position, time, or detector state, so that the test probes generalization across detector conditions rather than statistical resampling. A held-out source catches misspecification invisible to any single source, such as a yield model that fits AmLi data but misses YBe data, and held-out detector states stress-test the model under changed operating conditions. Both frequentist goodness-of-fit and posterior-predictive tests can quantify the model--data agreement in these comparisons \cite{xenonnt_wimp_model_2025}. Repeated pseudoexperiments test something different: the coverage of the full interval or hypothesis-test procedure, which can fail even when the model is correct \cite{direct_dm_reporting_2021}.

In practice, LZ tested its accidental-coincidence model in unphysical-drift-time events, elevated photon/electron-rate data, AmLi calibration data, and samples failing pulse selections; the reported binned goodness-of-fit p-values all exceeded 0.05 \cite{lz_lightdm_cevns_2025}. At low threshold, validation must also test the transition from a source-enriched calibration sample to the background composition and event-building conditions of science data; science-data sidebands provide this final held-out comparison in the discovery data themselves.

Reserving held-out data has an opportunity cost. For a fixed science exposure, a fraction $f$ of the calibration exposure spent on held-out sources, detector periods, or a split of a single dataset is not available for parameter estimation. This holds even when the held-out data differ from those used in the fit, since the calibration time spent acquiring them could otherwise have been used to collect fitting data. Where the calibration constraint is statistically limited, its uncertainty then grows by approximately $1/\sqrt{1-f}$, or about 12\% for $f=0.2$. The effect on the physics result is smaller when, as suggested in section~\ref{sec:photoneutron}, the calibration uncertainty propagated to the result is subdominant to the statistical uncertainty of the science data. We can use a counting experiment as an illustrative example. Suppose an expected signal $s$ and an expected background $b$, where $b$ is constrained by a control measurement with an expected $\tau b$ events. The factor $\tau$ is thus the ratio of the background statistics in the calibration to those expected in the science data. Evaluated with the Asimov data set, the median discovery significance is \cite{cowan_asimov_2011,canonero_cowan_2026}
\begin{equation}
Z_\mathrm{A} = \left[-2\left((s+b)\ln\frac{s+(1+\tau)b}{(1+\tau)(s+b)} + \tau b\ln\left(1+\frac{s}{(1+\tau)b}\right)\right)\right]^{1/2},
\label{eq:asimov_onoff}
\end{equation}
and holding out a fraction $f$ of the control exposure replaces $\tau$ by $(1-f)\tau$. For $s=b=10$ and $f=0.2$, $Z_\mathrm{A}$ decreases by 6\%, 3.5\%, and 1.4\% for $\tau=1$, 3, and 10, respectively; for $s=5$, $b=2$, and $\tau=3$, the decrease is 4\%. Although it constrains only a background normalization, the same scaling suggests that reserving a modest fraction of the calibration exposure for validation costs little in final sensitivity if the background-like calibration sample is larger than the science data.

Simulation-based inference (SBI) is applicable when a forward simulator is available and direct likelihood evaluation is intractable \cite{sbi_review_2020}. Machine-learning implementations can retain waveform-level or event-level information that is difficult to express in a compact analytic likelihood; the likelihood-free reconstruction, DARWIN anomaly-search, and continuous-normalizing-flow field-inference studies cited here use simulated detector data \cite{simola_sbi_2019,xlzd_deep_learning_2026,cnf_efield_2026}. Because these methods inherit any misspecification of the simulator they are trained on, simulator validation becomes correspondingly more important. Calibration data provide the real-data anchor for coverage tests, posterior calibration, and detection of domain shift arising from changes in source spectrum, field, position, time, threshold, reconstruction, or detector state, or simply due to imperfect modeling of the detector. Calibration data can also correct rather than only detect such shifts by serving as training data: a source fixes the conditions of a real event population, so calibration events supply labeled examples from which a reconstruction or response model can be fitted directly \cite{xenonnt_s2only_2026,exo200_dnn_2018,exo200_gan_2023}, or with which a simulator-pretrained model could be fine-tuned. Testing the newer inference methods on real calibration data is a next step. Training use consumes calibration data, so a training-validation split must be planned for; the labels also carry their own uncertainty, since the source spectrum, position, and background admixture in the calibration sample are themselves inferred. Reserving validation data then carries the same opportunity cost as above, although model performance generally depends on the training-sample size less predictably than the uncertainty of a fitted parameter does.

\section{Outlook: co-designing calibration and discovery inference}
\label{sec:outlook}

The first priority, signal-region coverage, is to ensure that all science channels have sufficient calibration coverage, and to allocate calibration exposure by its expected reduction of the uncertainty on the measurement of the targeted science channel. Coverage gaps should be evaluated in the same energy, position, time, topology, and detector-state variables used by the discovery analysis. This criterion favors complementary in situ sources and control samples whose combined constraints reduce the degeneracies between response, acceptance, and background morphology in the signal region.

The second priority, uncertainty propagation, is to publish likelihood-ready calibration products, a stable interface between calibration and inference. Machine-readable products should record parameter correlations, model and software versions, detector conditions, provenance, and the variables on which each constraint depends. Explicit validity domains and extrapolation limits make the result auditable and clarify which microphysical constraints are reusable and which response components remain detector-specific. Machine-learning-accelerated inference approaches such as SBI can also be helpful here, as they could provide a high-performance basis for likelihoods upon which more complicated nuisance parameter constraints or marginalization procedures can be built.

The third priority, held-out validation, is to make validation a planned calibration output; this is particularly important because fully held-out validation remains atypical in current practice. Such planning would reserve genuinely held-out sources or detector periods for prediction tests, alongside detector-state stress tests, pseudoexperiment coverage, and science-sideband checks. Where calibration uncertainties are subdominant, the counting example of section~\ref{sec:validation} suggests that reserving a modest fraction of the calibration exposure for these tests costs little in final sensitivity. Methods that use higher-dimensional observables, including SBI and other machine-learning approaches, should be adopted together with tests that expose simulator misspecification and domain shift in the signal region; where calibration data also train or fine-tune these models, the split between training and held-out validation samples becomes part of the calibration plan itself.

Discovery-oriented calibration connects detector operation, background inference, and statistical interpretation into a single experimental program. For future liquid-xenon observatories, its success should be judged by how robust the resulting physics conclusions are to calibration and background uncertainties.

\ack{LLMs (OpenAI GPT 5.6, Anthropic Fable 5, and Anthropic Opus 5.5) were used to assist in the preparation of this manuscript. The substantive content, including core ideas and arguments, was developed by the authors. AI agents were used to improve grammar and clarity, to verify all references, and to search for additional relevant literature. The authors have reviewed and edited all AI-generated content as necessary.}

\funding{This work was supported by the National Natural Science Foundation of China (No. W2543014), Zhejiang Provincial Natural Science Foundation of China (No. LQKWL26A0501), and the National Institute of Education (NIE), Singapore, under an NIE Start-up Grant [Project ID (NIE-SUG 6/26 QJ)]. Any opinions, findings and conclusions or recommendations expressed in this material are those of the author(s) and do not reflect the views of the National Institute of Education, Singapore.}

\data{No new datasets were generated for this article. The manuscript uses published literature and arXiv preprints.}

\bibliographystyle{iopart-num}
\bibliography{references}

\end{document}